# Cooperative optical probing of magnetic polymorphism in A-type layered antiferromagnets

Hang Zhou,[1,2] Jie Hou,[3] Zi-Hao Feng,[3] Peng Li,[4] Wenjian Lu,[1] Yuping Sun,[6,1,7] Rui-Chun Xiao,[3, 5*] Ding-Fu Shao[1†]

[1] *Key Laboratory of Materials Physics, Institute of Solid State Physics, Hefei Institutes of Physical Science, Chinese Academy of Sciences, Hefei 230031, China*

[2] *University of Science and Technology of China, Hefei 230026, China*

[3] *Institute of Physical Science and Information Technology, Anhui University, Hefei 230601, China*

[4] *School of Microelectronics, University of Science and Technology of China, Hefei 230026, China*

[5] *Anhui Provincial Key Laboratory of Magnetic Functional Materials and Devices, School of Materials Science and Engineering, Anhui University, Hefei 230601, China*

[6] *Anhui Province Key Laboratory of Low-Energy Quantum Materials and Devices, High Magnetic Field Laboratory, Hefei Institutes of Physical Science, Chinese Academy of Sciences, Hefei 230031, China*

[7] *Collaborative Innovation Center of Microstructures, Nanjing University, Nanjing 210093, China*

[*]xiaoruichun@ahu.edu.cn; [†]dfshao@issp.ac.cn

Layered antiferromagnets provide a unique platform for exploring magnetic polymorphism arising from the layer degree of freedom, where increasing layer number leads to a rapidly expanding landscape of layer-dependent magnetic configurations. Identifying these magnetic polymorphs is essential for understanding the microscopic origin of magnetic switching, symmetry breaking, and emergent functionalities in layered magnets. Here, we show that cooperative optical probing by combining the magneto-optical Kerr effect (MOKE) and second-harmonic generation (SHG) enables the detection of magnetic polymorphism in A-type layered antiferromagnets. Through effective-model analysis and first-principles calculations, we demonstrate that MOKE selectively probes the net magnetization, whereas SHG provides complementary information on layer-dependent magnetic configurations due to its sensitivity on symmetry. Applying this approach to few-layer CrSBr, we show that distinct magnetic polymorphs exhibit unique optical fingerprints and can be identified by combining of these two optical responses. Our work establishes an order-parameter-selective optical strategy for decoding layer-dependent magnetic states in van der Waals antiferromagnets.

## I. INTRODUCTION

The layer degree of freedom in two-dimensional (2D) van der Waals (vdW) magnets provides an unprecedented platform for constructing and manipulating unconventional magnetic states[1-4]. Each individual magnetic layer in layered magnets can serve as an independent magnetic unit with two possible orientations[1,5-12][Fig. 1(a)]. In A-type layered antiferromagnets (AFMs), ferromagnetic intralayer ordering coexists with antiferromagnetic interlayer coupling, leading to a rich landscape of layer-dependent physical phenomena[1,13-25].

Recently, the layer-dependent magnetic switching behaviors have been discovered. In the strong interlayer-coupling limit, magnetic states in all layers tend to reverse collectively, resulting in Stoner–Wohlfarth-like binary switching between two oppositely polarized states[26]. In contrast, when the interlayer exchange interaction is weak, individual layers can undergo step-like spin reversal under external perturbations. Furthermore, as the number of layers increases, the number of possible magnetic states grows rapidly due to the combinatorial nature of layer-resolved spin arrangements, giving rise to magnetic polymorphism[10,11,27-29][Fig 1(b) and 1(c)]. It provides an additional degree of freedom for magnetic information storage, spintronic functionalities, and the exploration of emergent magnetic phenomena. A representative example is CrSBr, where magnetic polymorphism and thickness-dependent magnetic transitions have been experimentally observed[27,30,31]. Precisely identifying these magnetic states and their transition pathways is essential for understanding the microscopic origin of magnetic polymorphism, and exploring novel magnetic functionalities.

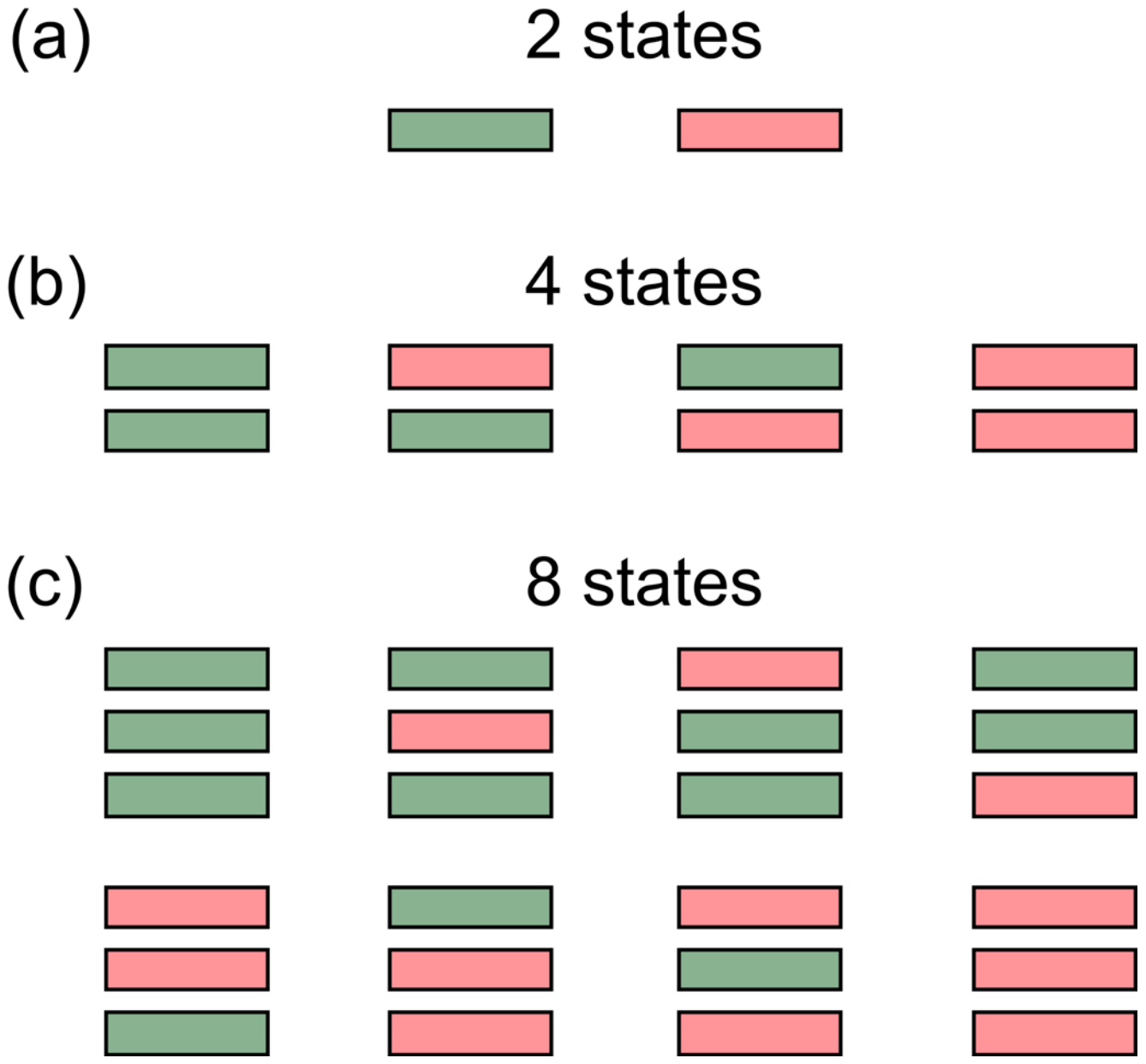

FIG. 1. (a) Two magnetic states for a monolayer, (b) four states for a bilayer, and (c) eight states for a trilayer of vdW magnetic materials. Green and pink indicate the layers with opposite magnetization orientations.

Optical methods are widely employed to detect the magnetic states in 2D magnets. For example, magneto-optical Kerr effect (MOKE) provides a direct probe of magnetic moments through the anomalous optical conductivity (AOC)[5,32,33]. Nevertheless, MOKE mainly reflects the net magnetization and therefore cannot distinguish distinct magnetic configurations that possess the same total magnetic moment. Different layer-resolved spin arrangements may thus exhibit identical MOKE responses despite having fundamentally different interlayer magnetic correlations. On the other hand, second harmonic generation (SHG), which is highly sensitive to symmetry, has been widely used as a powerful probe method for 2D magnets[22,26,31,34-36]. However, SHG alone is also insufficient for a complete identification of magnetic polymorphs, since magnetic configurations preserving inversion symmetry may yield vanishing SHG responses. In principle, combining the optical probes such as MOKE and SHG, the magnetic polymorphism in A-type layered AFMs can be resolved. However, the underlying physical mechanism and symmetry relations of the two optical methods require further systematic investigation.

In this work, we theoretically investigate the MOKE and SHG responses of magnetic polymorphism in A-type layered AFMs. Through effective-model analysis and first-principles calculations, we demonstrate that MOKE selectively probes the net magnetization, whereas SHG provides complementary information on layer-dependent magnetic configurations due to its sensitivity on symmetry. Using few-layer CrSBr as a representative example, we show that distinct magnetic polymorphs exhibit unique optical fingerprints and can be identified by combining these two optical responses. Our results establish an order-parameter-selective optical strategy for decoding the magnetic states and provide a general approach for investigating layer-dependent magnetism in vdW AFMs.

# II. EFFECTIVE-MODEL ANALYSIS

First, we employ a toy model of A-type AFMs to elucidate the symmetry rules underlying the MOKE and SHG responses. The effective Hamiltonian of an $n$-layer A-type AFMs consists of ferromagnetically ordered monolayers with a honeycomb lattice [Fig. 2(a)]. The Hamiltonian of each monolayer indexed by $i$, is described by the magnetized Kane-Mele model [37-39]:

$$
\begin{aligned}
H_{ii} = {} & t \sum_{p,q,\alpha} c_{p\alpha}^{\dagger} c_{q\alpha} + \lambda_{M,i} \sum_{p} c_p^{\dagger} s^z c_p \\
& + \mathrm{i}\lambda_{\mathrm{SO}} \sum_{\langle(p,q)\rangle} \nu_{pq}\, c_p^{\dagger} s^z c_q \\
& + \lambda_R \sum_{\langle(p,q)\rangle} \mu_{pq}\, c_p^{\dagger} \left(s \times d_{pq}\right)_z c_q.
\end{aligned} \tag{1}
$$

The honeycomb lattice has two non-equivalent atoms [$A(B)$ site]. $p$ and $q$ are the site indexes, $\alpha$ is the spin index, $s$ is the Pauli matrix, $d_{pq}$ is the unit vector pointing from the $p$ th site toward the $q$ th site, $t$ is the nearest hopping parameter, $\lambda_{SO}$ is the spin-orbit coupling (SOC) parameter associated with the spin-conservation hopping, $\lambda_R$ is the intrinsic Rashba SOC parameter breaking the spin-conservation but preserved in $\hat{P}$ symmetry, $v_{pq} = \frac{d_p \times d_q}{|d_p \times d_q|} = \pm 1$ and $\mu_{pq} = \pm 1$ for the $A(B)$ site. $\lambda_{M,i}$ is on-site magnetic exchange

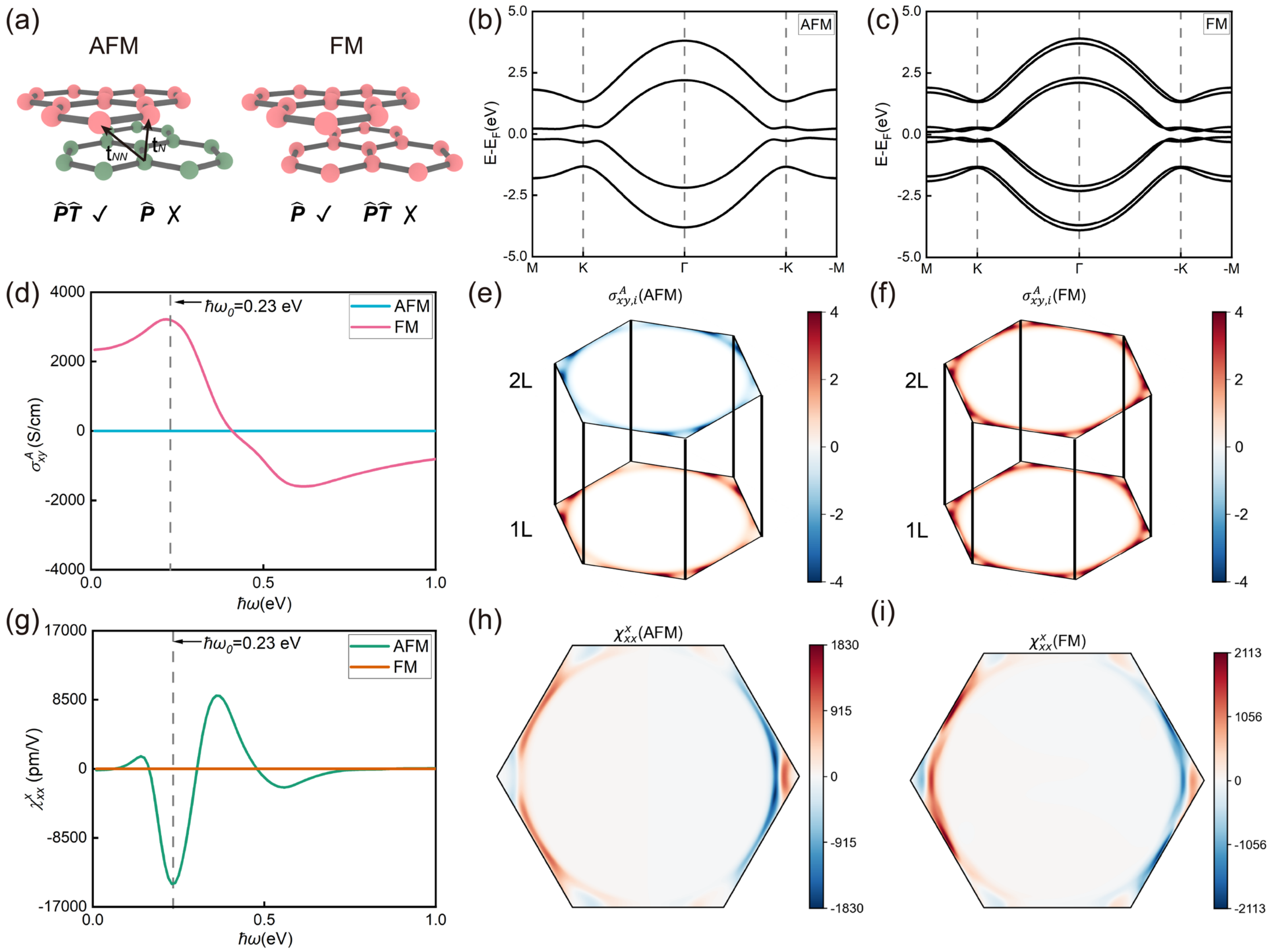

FIG. 2. (a) Schematic bilayer antiferromagnetic and ferromagnetic configurations. (b, c) Band structures of the antiferromagnetic and ferromagnetic configurations, respectively. (d) Calculated AOC spectra from the effective model. (e, f) k-resolved AOC $\sigma_{xy,i}^{A}$ at $\hbar\omega = 0.23\ eV$ in each layer for the antiferromagnetic and ferromagnetic configurations, respectively. (g) Calculated SHG spectra. (h, i) k-resolved SHG tensor component $\chi_{xx}^{x}$ at $\hbar\omega = 0.23\ \mathrm{eV}$ for the antiferromagnetic and ferromagnetic configurations, respectively.

interactions of $i$-th layer, and it indicates the magnetization direction ($+z$ or $-z$).

When only the nearest layer coupling is considered, the Hamiltonian of an $n$-layer A-type antiferromagnetic state [Fig. 2(a)] is

$$H = \begin{bmatrix} H_{11} & H_{12} & 0 & 0 \\ H_{21} & \ddots & \ddots & 0 \\ 0 & \ddots & \ddots & H_{(n-1)n} \\ 0 & 0 & H_{n(n-1)} & H_{nn} \end{bmatrix}. \quad (2)$$

where the $H_{ii}$ is the intralayer hopping, $H_{i(i-1)}$ is the interlayer hopping term. The A-type antiferromagnetic state has staggered $\lambda_{M,i}$, while the ferromagnetic state has the same $\lambda_{M,i}$ in each layer. We take typical parameters $t = 1\ eV$, $|\lambda_{M;i}| = 0.8\ eV$, $\lambda_{SO} = 0.1\ eV$, and $\lambda_R = 0.2\ eV$ within the monolayer, and consider the hopping parameters $t_N = 0.2\ eV$ and $t_{NN} = 0.01\ eV$ between the nearest and next nearest magnetic atoms of the two adjacent layers[14].

We first consider a bilayer system as the simplest example of magnetic polymorphism, where different layer configurations provide distinct magnetic states. The bilayer A-type AFMs have four magnetic polymorphs [Fig.1(b)].

We consider the typical antiferromagnetic state and ferromagnetic state, as shown in Fig. 2(a). For the antiferromagnetic state, this Hamiltonian results in a spin-degenerate band structure enforced by $\hat{P}\hat{T}$ symmetry, with a band gap around the Fermi level ($E_F$) opened by SOC [Fig. 2(b)]. In comparison, the ferromagnetic state exhibits band splitting due to its net magnetic moment [Fig. 2(c)]. The antiferromagnetic state has no net magnetization due to interlayer neutralization; therefore, we can expect that its MOKE signal vanishes, while the ferromagnetic state has the MOKE signal due to the nonzero magnetization. The AOC spectra of the bilayer antiferromagnetic and ferromagnetic configurations, as shown in Fig. 2(d), are consistent with the above analysis.

To illustrate the relationship between the net magnetization $m$ and MOKE response, we further project the AOC onto individual layers at $\hbar\omega = 0.23\ eV$ using the layer-projection method[14,18]. AOC is an axial vector and therefore shares the same symmetry properties as the magnetization. Thus, in the antiferromagnetic configuration, the combined $\hat{P}\hat{T}$ symmetry enforces $\hat{P}\hat{T}m_1 = -m_2$, and $\hat{P}\hat{T}\sigma_{xy,1}^{A}(\mathbf{k}) = -\sigma_{xy,2}^{A}(\mathbf{k})$[32] as shown in Fig. 2(e), where $m_i$ and $\sigma_{xy,i}^{A}$ denote the net magnetization and AOC of the $i$-th layer, respectively. This relation forces the total AOC to vanish in the antiferromagnetic configuration. Similarly, in the ferromagnetic configuration, the inversion symmetry forces $\hat{P}m_1 = m_2$ and $\hat{P}\sigma_{xy,1}^{A}(\mathbf{k}) = \sigma_{xy,2}^{A}(-\mathbf{k})$ [Fig. 2(f)], and thus allows a finite total AOC to emerge.

In contrast to MOKE, SHG probes spatial symmetry breaking induced by the magnetic stacking configurations. In the antiferromagnetic state of the bilayer model, inversion symmetry is broken which permits the emergence of SHG. The constraints of threefold rotation $\hat{C}_{3z}$ and the twofold rotation $\hat{C}_{2x}$ allow the in-plane SHG tensor components $\chi_{xx}^{x} = -\chi_{yy}^{x} = -\chi_{xy}^{y}$. As shown in Fig. 2(g), the antiferromagnetic configuration exhibits a finite SHG response, whereas the ferromagnetic configuration preserves $\hat{P}$ symmetry and therefore shows a vanishing SHG response. We also calculate the k-resolved SHG coefficients of $\chi_{xx}^{x}$ at $\hbar\omega = 0.23\ eV$. For the antiferromagnetic configuration, the therein $\hat{P}\hat{T}$ symmetry forces $\hat{P}\hat{T}\chi_{xx}^{x}(\mathbf{k}) = \chi_{xx}^{x}(\mathbf{k})$[18], allowing a finite SHG contribution [Fig. 2(h)]. By contrast, the $\hat{P}$ symmetry in the ferromagnetic configuration enforces $\hat{P}\chi_{xx}^{x}(\mathbf{k}) = -\chi_{xx}^{x}(-\mathbf{k})$, so that the SHG response cancels after Brillouin-zone integration [Fig. 2(i)]. These results demonstrate the different roles of MOKE and SHG: MOKE is sensitive to the net magnetic moment $m$, whereas SHG probes inversion-symmetry breaking[14]. Thus, we can coordinate MOKE and SHG to detect more magnetic states in principle.

To demonstrate the generality of the cooperative optical method, we apply our method to multilayer A-type cases. For the interlayer-free AFMs, the number of magnetic polymorphs with net magnetic moment $m$ in an $n$-layer $(m <= n)$ A-type antiferromagnetic state follows Yang Hui’s triangle[27]:

$$N_P(n,m) = \frac{n!}{\left[\frac{n+m}{2}\right]!\left[\frac{n-m}{2}\right]!}. \tag{3}$$

We take the trilayer A-type AFMs as an example. The total number of magnetic configurations is given by $N_{P,total} = N_P(3,1) + N_P(3,3) + N_P(3,-1) + N_P(3,-3) = 8$. These include $(F-3)(\uparrow\uparrow\uparrow)$, $(A-1)(\uparrow\downarrow\uparrow)$, $(M-1a)(\uparrow\uparrow\downarrow)$, and $(M-1b)(\downarrow\uparrow\uparrow)$. The other four are generated by $\hat{T}$ symmetry, namely: $(F-\bar{3})(\downarrow\downarrow\downarrow)$, $A-\bar{1}(\downarrow\uparrow\downarrow)$, $M-\bar{1}a(\downarrow\downarrow\uparrow)$, and $M-\bar{1}b(\uparrow\downarrow\downarrow)$[27,31].

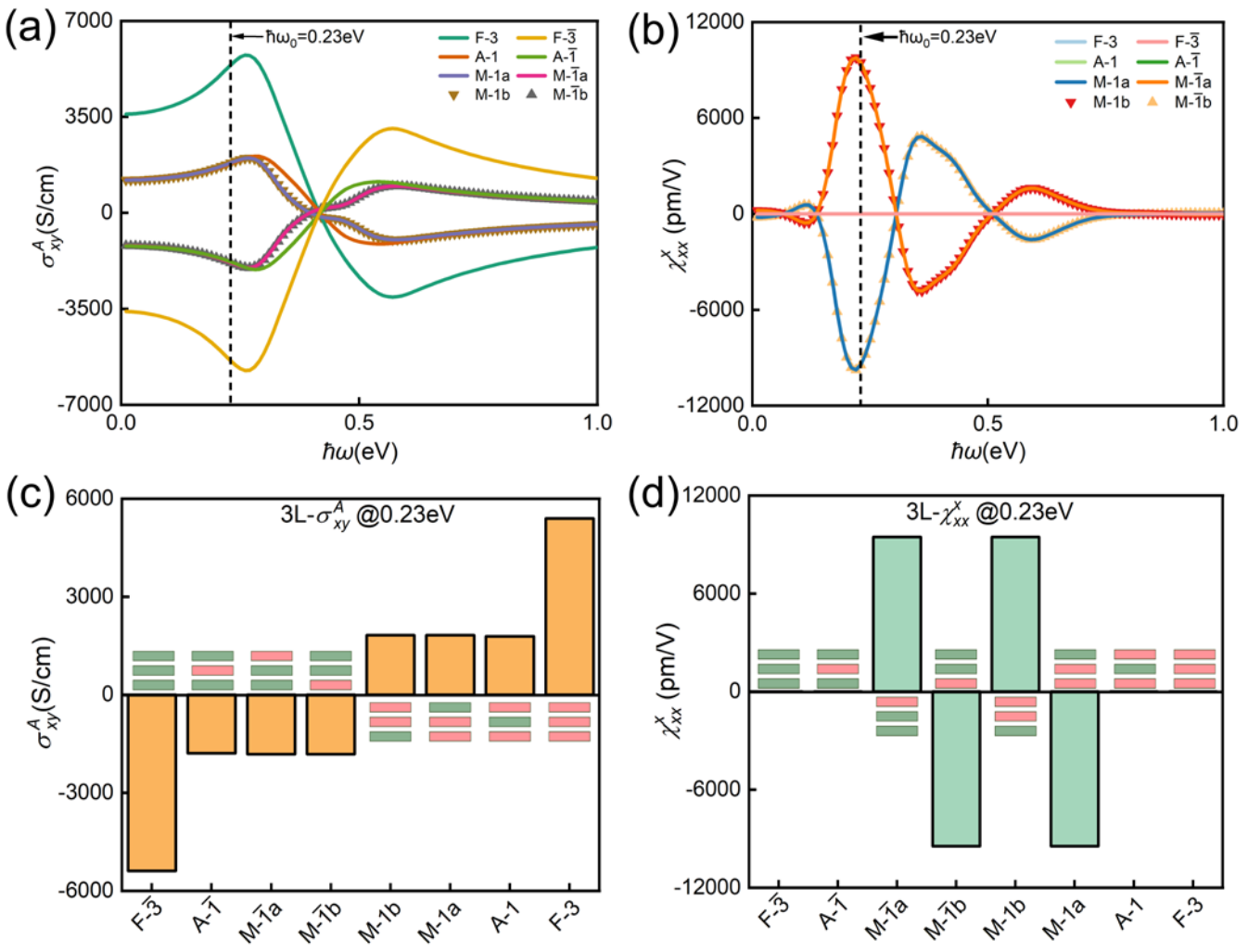

FIG. 3. Optical fingerprints of magnetic polymorphism in a trilayer model. (a, b) AOC $\sigma_{xy}^{A}$ and SHG response $\chi_{xx}^{x}$ of trilayer magnetic for all polymorphs. (c, d) Values of $\sigma_{xy}^{A}$ and $\chi_{xx}^{x}$ at $\hbar\omega = 0.23\ eV$ for all trilayer magnetic polymorphs.

We calculate the AOC spectra for all possible trilayer magnetic polymorphs, as shown in Fig. 3(a). The total AOC can be approximated as the sum of the layer-resolved contributions, $\sigma_{xy}^{A} = \sum_i \sigma_{xy,i}^{A}$, which yields $\sigma_{xy}^{A} \propto m$ (total magnetization), as demonstrated in Fig. 3(c). Consequently, interlayer-free AFMs exhibit a step-like MOKE signal under field sweeping. Such characteristics have been observed in $CrI_3$ [40].

However, MOKE alone cannot distinguish polymorphs that share the same net magnetization, such as $A-1$, $M-1a$ and $M-1b$, which have the same net magnetic moment [Fig. 3(c)]. By contrast, SHG can differentiate these states via their distinct spin stacking configurations. The $M-1a$ and $M-1b$ states break inversion symmetry while preserving threefold rotational symmetry ($\hat{C}_3$), which allows the independent tensor elements $\chi_{xx}^{x}$ and $\chi_{xx}^{y}$. Taking $\chi_{xx}^{x}$ as an example, the $M-1a$ and $M-1b$ states are connected by inversion symmetry, which enforces $\hat{P}\chi_{xx}^{x}(M-1a) = -\chi_{xx}^{x}(M-1b)$. In contrast, $A-1$ state preserves $\hat{P}$ symmetry and therefore exhibits no SHG response [Fig. 3(b)]. Consequently, all magnetic polymorphs can be effectively distinguished by the combined use of MOKE and SHG.

Table I. Relative magnetization with respect to the $A-1$ state, magnetic space groups, inversion symmetries, SHG responses, and MOKE responses for the magnetic polymorphs in trilayer CrSBr.

| Magnetic polymorph | Relative magnetization | Magnetic space group | Inversion symmetry $\hat{P}$ | SHG | MOKE |
| --- | --- | --- | --- | --- | --- |
| $F-\bar{3}$ | -3 | Pm’mn’ | √ | × | √ |
| $A-\bar{1}$ | -1 | Pm’mn’ | √ | × | √ |
| $M-\bar{1}$ | -1 | Pm’m2’ | × | √ | √ |
| $M-1$ | 1 | Pm’m2’ | × | √ | √ |
| $A-1$ | 1 | Pm’mn’ | √ | × | √ |
| $F-3$ | 3 | Pm’mn’ | √ | × | √ |

Furthermore, as the number of layers increases, 2D A-type AFMs can host a greater variety of magnetic polymorphs[10,27]. We apply the same methodology to analyze the MOKE and SHG properties of a four-layer effective model, with the details provided in SM [41].

# III. First-principles calculations on trilayer CrSBr

Here, we take trilayer CrSBr as a representative example to perform first-principles calculations to demonstrate cooperative MOKE–SHG characteristics. CrSBr has been experimentally identified as an interlayer-free AFMs with magnetic polymorphs[26,27,30,31,51]. Below the Curie temperature (~160 K), the spins of Cr atoms are oriented along the $y$ axis[52], as shown in Fig. 4(a).

Its space group of the parent phase is $Pmmn$, which permits inversion symmetry [Fig. 4(b)]. However, different magnetic stacking configurations give rise to distinct net magnetizations and symmetries. Among the six typical magnetic polymorphs considered here, all possess nonzero magnetizations and thus exhibit finite MOKE responses. By contrast, only the $M-1$ and $M-\bar{1}$ states break $\hat{P}$ symmetry and can therefore support a finite SHG response, as summarized in Table I.

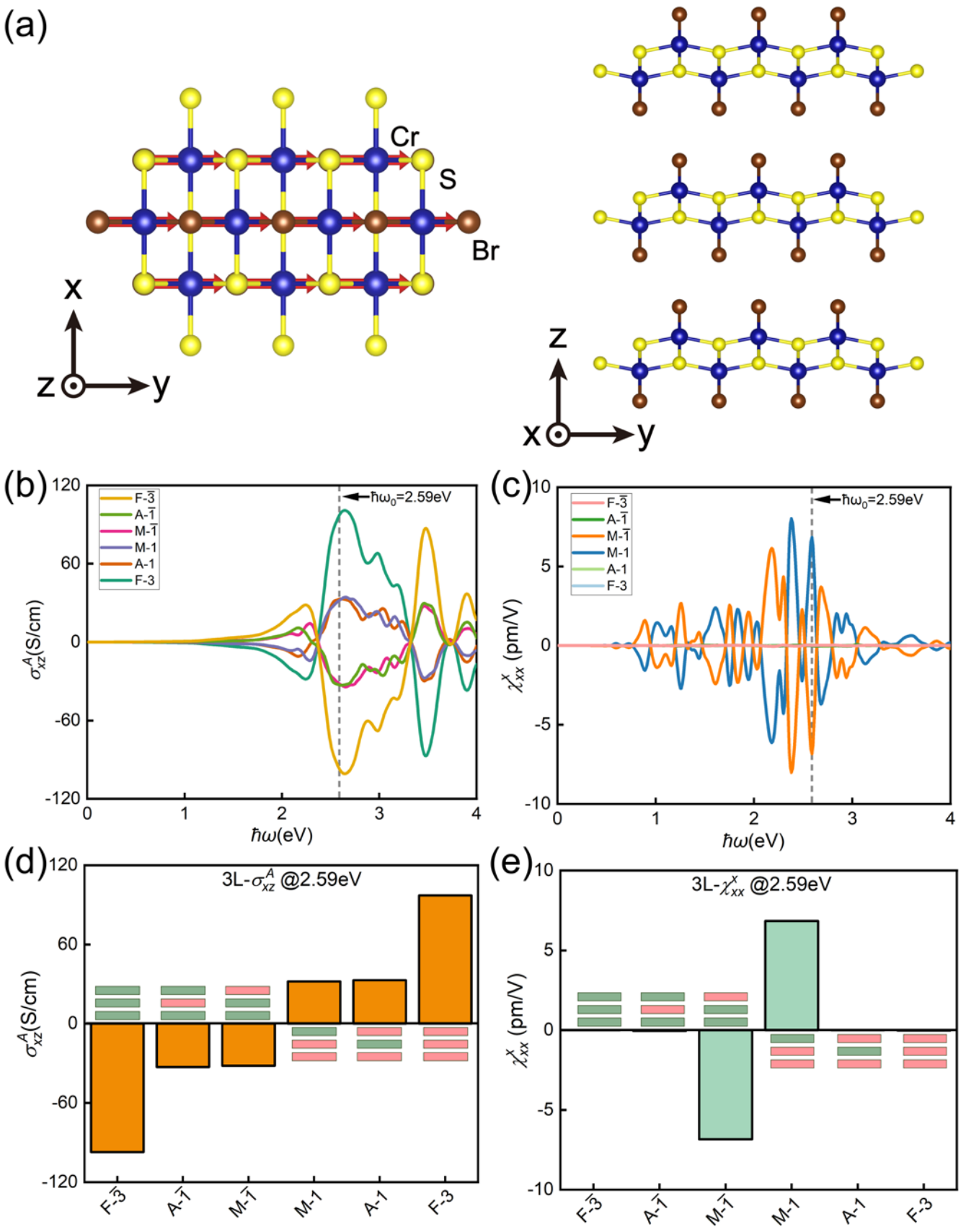

FIG. 4. First-principles optical responses of trilayer CrSBr. (a) Crystal structure of trilayer CrSBr. (b, c) Calculated AOC $\sigma_{zx}^{A}$ and SHG tensor component $\chi_{xx}^{x}$ for 6 typical magnetic polymorphs. (d, e) Peak values of $\sigma_{zx}^{A}$ and $\chi_{xx}^{x}$ at $\hbar\omega = 2.59$ eV.

First, we calculate the MOKE response of these polymorphs. With the magnetization aligned along the $y$ axis, the system yields the AOC tensor component $\sigma_{zx}^{A}$, as illustrated in Fig. 4(b). The net magnetization of the $F-3$ configuration is three times greater than that of the $A-1$ configuration. Accordingly, the AOC of the $F-3$ configuration is about three times larger than that of the $A-1$ configuration. This scaling behavior has also been observed in four-layer CrSBr, which exhibits clear interlayer-free AFMs characteristics[26]. However, the $A-1$ state and $M-1$ state share the same net magnetization and therefore cannot be distinguished by MOKE alone.

To address their optical differences, we analyze their SHG characteristics. The magnetic point group of the $M-1$ polymorph is $m'm2'$. It allows the time-reversal even (T-even) SHG tensor components $\chi_{xxz}^{x}$, $\chi_{yyz}^{y}$, $\chi_{xxx}^{z}$, $\chi_{yy}^{z}$, $\chi_{zz}^{z}$ and the time-reversal odd (T-odd) SHG tensor components $\chi_{xx}^{x}$, $\chi_{yy}^{x}$, $\chi_{zz}^{x}$, $\chi_{xy}^{y}$, $\chi_{xz}^{z}$ according to the isomorphic group method[53]. In contrast, the $A-1$ state possesses $\hat{P}$ symmetry as given in Table I, and therefore exhibits no SHG signal. As a representative component, $\chi_{xx}^{x}$ spectrum for all polymorphs is shown in Fig. 4(c), which is consistent with the above symmetry analysis. Furthermore, $M-1$ and $M-\bar{1}$ are connected by $\hat{T}$ symmetry can be distinguished by the interference between T-odd and T-even SHG responses[22]. Experimentally, SHG has been detected in bilayer antiferromagnetic CrSBr[10]. Moreover, the calculated SHG susceptibility of trilayer CrSBr reaches several pm/V, comparable to experimentally measurable values reported for monolayer $MoS_2$, indicating that the predicted SHG response should be experimentally detectable[54].

By incorporating the SHG and MOKE methods, we can unambiguously distinguish these polymorphs. The results are consistent with those obtained from the effective model calculations. Compared with the previous experimental study on trilayer CrSBr to identify the polymorphs[31], the cooperative method does not rely on a substrate to break inversion symmetry. Our approach is also applicable to four-layer CrSBr, as demonstrated in SM[41]. Furthermore, the MOKE and SHG responses exhibit multi-step switch behaviors for interlayer-free AFMs[27]. Beyond CrSBr, this framework is applicable to a broad class of A-type layered antiferromagnetic materials (for example $CrI_3$) where layer-dependent magnetic degrees of freedom generate rich magnetic-state landscapes.

# IV. CONCLUSION

In summary, we have investigated the optical signatures of magnetic polymorphism in A-type layered AFMs through effective-model analysis and first-principles calculations. By combining the MOKE and SHG effects, we demonstrate that MOKE selectively probes net magnetization, whereas SHG provides complementary information on magnetic configurations through symmetry-dependent nonlinear optical responses. Our work establishes an optical strategy for decoding magnetic polymorphism and understanding layer-dependent magnetism in vdW AFMs.

# ACKNOWLEDGMENTS

This work was supported by the National Key R&D Program of China (Grant Nos. 2024YFB3614100), the National Natural Science Foundation of China (Grants Nos. 12474100 12204009, 12241405, 12274411, 12404185, and 12474121), the Basic Research Program of the Chinese Academy of Sciences Based on Major Scientific Infrastructures (Grant No. JZHKYPT-2021-08), and the CAS Project for Young Scientists in Basic Research (Grant No. YSBR-084). Calculations were performed at Hefei Advanced Computing Center.